\documentclass[runningheads]{llncs}
\usepackage[T1]{fontenc}
\usepackage{graphicx}
\usepackage{amsmath,amssymb}
\usepackage{booktabs}

\usepackage{marvosym}
\usepackage[hidelinks]{hyperref}
\AtBeginDocument{}
\let\lncsbib\thebibliography
\renewcommand{\thebibliography}[1]{\lncsbib{#1}\setlength{\itemsep}{-1.2pt}}

\begin{document}
\title{Impact of Attack-Contaminated Traffic History on Unsupervised IoT Intrusion Detection}
\titlerunning{Impact of Attack-Contaminated Traffic History on IoT Intrusion Detection}
\author{Thi Thu Hang Nguyen\inst{1} \and Chien Trinh Nguyen\inst{1} \and Khac-Tuan Nguyen\inst{2,3} \and Hai-Chau Le\inst{3,4}\textsuperscript{(\Letter)}}
\authorrunning{T.T.H. Nguyen et al.}
\institute{Data and Intelligent Systems Laboratory, Posts and Telecommunications Institute of Technology, Hanoi, Vietnam\\
\and
University of Ulsan, Ulsan, Korea \\
\and
Institute of Advanced Interdisciplinary Research, Van Lang University, Ho Chi Minh City, Vietnam
\and
Faculty of Digital Technology and Communications, University of Phuong Dong, Hanoi, Vietnam, \email{chau.lh@vlu.edu.vn}}

\maketitle
\vspace{-5pt}\vspace{-5pt}\vspace{-5pt}\vspace{-5pt}
\begin{abstract}
Unsupervised intrusion detectors for the Internet of Things (IoT) often use the recent traffic history of a device to evaluate a new flow. In an infected device, attack flows contaminate this history. In this paper, we investigate the impact of this contamination and propose a context-free admission (CFA) rule, which stores a flow only if it looks benign without using the history. On 14 held-out captures of IoT-23, the contaminated history reduces the mean area under the ROC curve (AUROC) of a flow-matching detector from 0.694 without history to 0.398, and CFA removes this loss. A test on nine devices of CTU-SME-11, with hypotheses fixed in advance, confirms that previous attack flows hide later ones, with an AUROC loss of 0.144 compared with attack-free history (0.287 on IoT-23). However, it confirms neither the loss compared with no history nor the benefit of CFA. Hence, detectors with and without history should be compared on infected devices.
\end{abstract}
\vspace{-5pt}\vspace{-5pt}\vspace{-5pt}\vspace{-5pt}

\section{Introduction}\vspace{-5pt}
Intrusion detection systems (IDS) are necessary to protect Internet of Things (IoT) devices. Our previous supervised solutions, based on feature selection and machine learning, achieved an accuracy of 99.94\% on IoT-23 (binary, five-fold cross-validation)~\cite{pso} and 98.91\% on TON-IoT~\cite{gat}. However, they classify flows independently, and in cross-validation, training and test flows may come from the same device. On other datasets, the performance decreases when whole attack campaigns are held out~\cite{campos}. Unsupervised detectors learn only from benign traffic to detect unknown attacks, and recent ones use flow context~\cite{graphids,flowtransformer}.

These detectors assume that the recent traffic of a device is benign, as in training, which is not valid for an infected device. In the 14 IoT-23 captures considered here, attack flows account for 95\% of the 16 flows before an attack flow and 50\% of those before a benign flow. RUIDS considers temporal context and data contamination~\cite{ruids}, but, to our understanding, for the training data, whereas we study contaminated history in the detection phase. For time series, AFMF masks the most recent inputs of a suspicious point step by step~\cite{afmf}, and DRPAD replaces suspicious points with model estimates, but stops when more than about 5.5\% of a sequence is suspicious~\cite{drpad}. Both assume that anomalies are rare. Flow matching, which transforms noise into data by a learned velocity field~\cite{fm}, provides the anomaly score of TCCM~\cite{tccm}, and SGFM adds the previous window of a sensor series~\cite{sgfm}.

In this paper, we investigate the impact of attack-contaminated traffic history on unsupervised IoT intrusion detection. Firstly, three detectors are evaluated with raw, attack-free and no history to determine the performance loss. Secondly, the histories of attack and benign flows are contaminated separately to identify its source. Thirdly, we propose a context-free admission (CFA) rule, which selects the stored flows without using the history itself, and compare it with existing methods. The evaluation uses devices not seen in training, and the findings on IoT-23 are tested on a second dataset, CTU-SME-11.
\vspace{-10pt}
\section{History-Based Detection with Context-Free Admission}\vspace{-5pt}
\subsection{Overall Procedure and Traffic History}
\begin{figure}[ht]
\vspace{-5pt}
\centering\includegraphics[width=\textwidth]{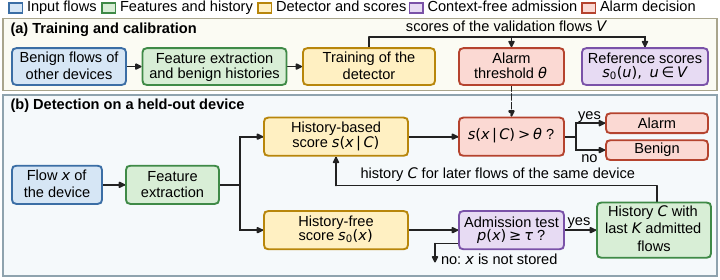}
\vspace{-20pt}\caption{Procedure of history-based detection with the proposed CFA rule.}\label{fig:proc}
\vspace{-20pt}\end{figure}

\vspace{-5pt}
As shown in Fig.~\ref{fig:proc}, the detector is trained with benign flows of other devices. An alarm is raised if the score $s(x\mid C)$ of a flow $x$ with the history $C$ of its device exceeds a threshold $\theta$. A history-free score $s_0(x)$ decides whether $x$ is stored.
\vspace{-10pt}

Each flow is described by $d=12$ features: protocol, service, connection state, connection history and responder port, encoded by their training frequencies; log-scaled duration, bytes and packets in both directions; and indicators of missing duration and local destination. They are standardized and limited to $[-8,8]$. The history contains up to $K=16$ previous flows of the same host address, ordered by end time, with their log-scaled time gaps to $x$. Attack flows are removed by labels in training and validation, whereas raw history contains all flows.

\vspace{-5pt}\vspace{-5pt}\subsection{History-Based Detectors}\vspace{-5pt}
In the main detector, based on conditional flow matching, a temporal convolutional network~\cite{tcn} (kernel size 3, dilations 1, 2 and 4, 32 channels) encodes the latest 15 flows of $C$ into a vector $h$. With $\varepsilon\sim\mathcal N(0,I)$, $t\sim\mathcal U(0,1)$ and $x_t=(1-t)\varepsilon+tx$, a three-layer network $v$ with 128 hidden units minimizes $\mathbb E\,\lVert v(x_t,t,h)-(x-\varepsilon)\rVert^2$. The anomaly score $s(x\mid C)$ is this error divided by $d$ and averaged over 16 fixed pairs $(\varepsilon,t)$. In training, the whole history is removed with probability 0.3 and each history flow with probability 0.2, so an empty history gives the history-free score $s_0(x)$. We train for 60 epochs by AdamW (learning rate $10^{-3}$, weight decay $10^{-4}$, batch size 256). We also use an autoencoder whose decoder receives $h$, and the mean distance to the five nearest training flows, where each flow is combined with the mean of its history.

\vspace{-5pt}\vspace{-5pt}\subsection{Proposed Admission Rule and Compared Methods}\vspace{-5pt}
Let $V$ be the set of benign validation flows. With CFA, a flow $x$ is stored in the history only if $p(x)\ge\tau$, where $p(x)=(1+|\{u\in V: s_0(u)\ge s_0(x)\}|)/(1+|V|)$ and $\tau=0.5$, i.e., if $s_0(x)$ is at most about the median score of $V$. This is a conformal p-value~\cite{conformal}, but without guarantee for new devices.

Attack-free history is obtained by labels and is only a reference. For AFMF, a flow is suspicious if its score exceeds $\theta$. Its latest 1, 2, 4, 8 and 16 history flows are masked in turn, and the smallest error of each feature replaces the original one if the latter is more than three times larger. For DRPAD, suspicious flows are replaced by model estimates in later histories, and a sequence is the stream of one host. In robust training, 1 to 16 consecutive flows in half of the histories are replaced by copies of one flow with random training features plus noise.

\vspace{-5pt}\vspace{-5pt}\section{Performance Evaluation and Discussion}\vspace{-5pt}
\subsection{Datasets and Evaluation Setup}\vspace{-5pt}
From IoT-23~\cite{iot23}, we use 21 captures with timestamps and addresses, nine from a CSV version on GitHub (\texttt{aucad/\allowbreak{}sensor-\allowbreak{}data}) and 12 from the full release. Long captures are sampled as 20 evenly spaced blocks of 10,000 flows. The 14 captures with at least 26 flows per class are held out in turn. The models use up to 2,500 benign flows of each other capture, 80\% for training (19,082 to 21,042 flows) and 20\% for validation. These results are exploratory, since the setup and $\tau$ were selected on the same captures. An earlier version, with nine features and six nearly attack-free training captures, failed a planned test on 11 of the captures: neither the loss with raw history ($-0.044$, $-0.162$ to $0.048$) nor the gain of CFA ($0.056$, $-0.024$ to $0.147$) was confirmed.

CTU-SME-11~\cite{sme} contains one week of labeled traffic of 11 real devices (computers, phones and IoT devices) infected or exposed to attacks. We use the nine devices with the smallest files. The history contains all flows of a device, since many attacks come from outside.

Before evaluating any flow of CTU-SME-11, we fixed the method and three hypotheses on the AUROC of flow matching: raw history reduces it compared with no history (H1), CFA increases it compared with raw history (H2), and raw history used only for attack flows reduces it compared with attack-free history (H3). The AUROC uses up to 10,000 flows per class, and $\theta$ is the 95th percentile of the validation scores. The results are averaged over five seeds (three for the Transformer and other $K$), with 95\% bootstrap intervals and two-sided Wilcoxon tests over captures, Holm-corrected for H1 to H3 and exploratory otherwise.
\begin{figure}[t]
\vspace{-5pt}
\centering\includegraphics[width=\textwidth]{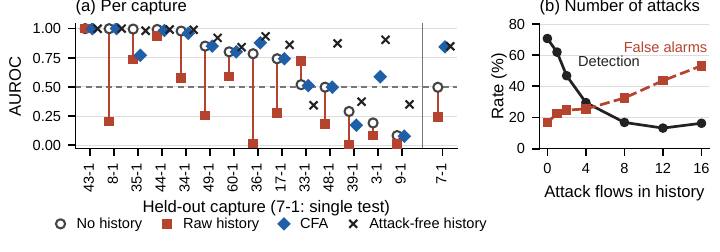}
\vspace{-20pt}\caption{Flow-matching detector on IoT-23: (a) AUROC of each held-out capture; (b) mean rates over eight captures versus the number of attack flows in the history.}\label{fig:main}
\vspace{-5pt}\end{figure}

\begin{table}[t]
\vspace{-5pt}
\caption{AUROC, difference to no history with 95\% interval, detection rate (DR, \%) and false-alarm rate (FA, \%) on IoT-23, and AUROC on CTU-SME-11 (SME).}\label{tab:main}
\vspace{-5pt}\centering\setlength{\tabcolsep}{1.6pt}\renewcommand{\arraystretch}{0.8}
\begin{tabular}{llccccc}
\toprule
& & \multicolumn{4}{c}{IoT-23 (exploratory)} & SME\\
\cmidrule(lr){3-6}
Detector & History & AUROC & Difference & DR & FA & AUROC\\
\midrule
TCCM~\cite{tccm} & None & .797 & -- & 57.8 & 26.4 & .681\\
\midrule
Flow matching & None & .694 & -- & 19.2 & 11.9 & .690\\
 & Raw & .398 & $-.296$ [$-.446$, $-.155$] & 17.4 & 35.5 & .660\\
 & Attack-free & .811 & $.117$ [$.021$, $.241$] & 69.6 & 19.0 & .816\\
 & AFMF~\cite{afmf} & .474 & $-.220$ [$-.358$, $-.098$] & 16.7 & 23.8 & --\\
 & DRPAD~\cite{drpad} & .397 & $-.298$ [$-.448$, $-.157$] & 17.8 & 36.5 & --\\
 & Robust training & .520 & $-.174$ [$-.283$, $-.089$] & 35.7 & 32.4 & --\\
 & CFA (proposed) & .702 & $.008$ [$-.053$, $.082$] & 37.4 & 18.0 & .703\\
\midrule
Autoencoder & None & .761 & -- & 29.7 & 15.8 & .771\\
 & Raw & .655 & $-.106$ [$-.198$, $-.030$] & 44.2 & 32.6 & .705\\
 & Attack-free & .753 & $-.007$ [$-.044$, $.024$] & 59.0 & 26.4 & .803\\
 & CFA (proposed) & .752 & $-.009$ [$-.018$, $-.001$] & 25.5 & 13.6 & .755\\
\midrule
Nearest neighbors & None & .811 & -- & 73.4 & 29.4 & .691\\
 & Raw & .681 & $-.130$ [$-.268$, $.004$] & 63.4 & 48.4 & .788\\
 & Attack-free & .816 & $.004$ [$-.067$, $.071$] & 80.3 & 37.0 & .796\\
 & CFA (proposed) & .766 & $-.045$ [$-.130$, $.034$] & 30.7 & 13.4 & .719\\
\bottomrule
\end{tabular}
\vspace{-5pt}\vspace{-5pt}\vspace{-5pt}\end{table}

\begin{table}[t]
\vspace{-5pt}
\caption{AUROC differences of flow matching (95\% intervals, Holm-corrected $p$).}\label{tab:hyp}
\vspace{-5pt}\centering\setlength{\tabcolsep}{2pt}\renewcommand{\arraystretch}{0.8}
\begin{tabular}{lcccc}
\toprule
& \multicolumn{2}{c}{IoT-23 (exploratory)} & \multicolumn{2}{c}{CTU-SME-11 (confirm.)}\\
\cmidrule(lr){2-3}\cmidrule(lr){4-5}
Hypothesis & Difference & $p$ & Difference & $p$\\
\midrule
H1: raw vs. none & $-.296$ [$-.446$, $-.155$] & .002 & $-.029$ [$-.078$, $.016$] & .359\\
H2: CFA vs. raw & $.304$ [$.148$, $.468$] & .002 & $.043$ [$.006$, $.080$] & .148\\
H3: raw (attacks only) & $-.287$ [$-.422$, $-.171$] & $<$.001 & $-.144$ [$-.254$, $-.062$] & .023\\
\bottomrule
\end{tabular}
\vspace{-5pt}\vspace{-5pt}\vspace{-5pt}\vspace{-5pt}\end{table}
\vspace{-5pt}\vspace{-5pt}
\subsection{Performance Loss Caused by Contaminated History}\vspace{-5pt}
As shown in Table~\ref{tab:main} and Fig.~\ref{fig:main}a, raw history reduces the AUROC of flow matching on IoT-23 by 0.296 compared with no history, in all captures except 33-1. At the threshold $\theta$, the false-alarm rate is tripled, whereas the detection rate is almost unchanged. At a false-alarm rate of 5\% on the test capture, the detection rate decreases from 41.0\% to 17.7\%. The median score of attack flows decreases in all 14 captures and that of benign flows increases in 11, hence AUROC values below 0.5. The loss is similar with a Transformer encoder (0.245), with $K=4$ (0.230) and $K=32$ (0.239), and compared with a model trained without history (0.297). It is smaller for the autoencoder and not clear for nearest neighbors, the best detector without history. On CTU-SME-11, H1 is not confirmed (Table~\ref{tab:hyp}), and nearest neighbors even perform better with raw history. Compared with attack-free history, however, raw history reduces the AUROC of flow matching by 0.413 on IoT-23 and 0.156 on CTU-SME-11 (0.065 to 0.276).

\subsection{Effect of Previous Attack Flows on Later Flows}\vspace{-5pt}
If only attack flows use the raw history, the AUROC is lower than with attack-free history in all 14 captures of IoT-23 and 8 of 9 devices of CTU-SME-11 (Table~\ref{tab:hyp}). This confirms H3: previous attack flows hide later ones. If only benign flows use it, the losses are 0.078 ($-0.028$ to 0.179) and 0.015 ($-0.003$ to 0.046).

In the eight IoT-23 captures with enough flows (Fig.~\ref{fig:main}b), two attack flows among 16 reduce the detection rate by 24 percentage points (95\% interval: 7 to 40), but the AUROC loss is not significant ($p>0.07$ in all cases). Time gaps and flow order do not explain the loss: attack-free history with raw time gaps achieves 0.813, and raw history in random order 0.396. Similarity between a flow and its history is one reason: with copies of the evaluated flow as history, 96\% of the attack flows but only 51\% of the benign flows have lower scores than with attack-free history. Benign history of other devices gives a low AUROC (0.532).

\vspace{-5pt}\vspace{-5pt}\subsection{Performance of CFA and Existing Methods}\vspace{-5pt}
On IoT-23, AFMF recovers 0.076 of the AUROC loss and robust training 0.122. DRPAD gives no improvement, as expected when most history flows are attacks, and removing duplicate flows or flows older than 60~s gives only 0.497 and 0.405. CFA removes the loss, but its AUROC is only 0.008 higher than without history, i.e., it prevents the loss but does not improve the detection. Random admission with the same rate achieves 0.565. CFA achieves 0.702 to 0.716 for $\tau$ from 0.3 to 0.8, but 0.578 for $\tau=0.2$. Admission by nearest neighbors or TCCM is not better (0.682 and 0.697). However, CFA admits less than 1\% of the benign flows in five captures, which is close to no history, and 60\% and 57\% of the attack flows in two others. Attacks that imitate typical flows could also be admitted. On CTU-SME-11, H2 is not confirmed, and CFA increases the false-alarm rate from 17.1\% (raw) to 21.5\%. An earlier planned test on capture 7-1 was in favor of CFA (0.843 against 0.497 without history), but with only 230 benign flows.

\vspace{-5pt}\vspace{-5pt}\subsection{Discussion and Limitations}\vspace{-5pt}
Attack-free history improves flow matching on both datasets, but is not available for infected devices. On CTU-SME-11, attack flows account for 75\% of the history before attack flows and 19\% before benign flows, less than on IoT-23. This may explain why H1 is not confirmed, but has not been verified. Detectors with and without history should be compared at the same false-alarm rate. This study also has limitations. Both datasets are from one laboratory, the captures may be dependent, and some have few benign flows (51 in 36-1). False-alarm rates far above 5\% indicate large differences between devices, and models trained on IoT-23 fail on CTU-SME-11 (AUROC of 0.311 without history).

\vspace{-5pt}\vspace{-5pt}\section{Conclusion}\vspace{-5pt}
In this paper, we have investigated the impact of attack-contaminated traffic history on unsupervised IoT intrusion detection and proposed the CFA rule. The results on IoT-23 and CTU-SME-11 show that previous attack flows hide later ones and reduce the detection performance compared with attack-free history. On IoT-23, raw history is also much worse than no history, and CFA removes this loss but does not outperform the detector without history. Neither result is confirmed on CTU-SME-11. Therefore, history should be used only if it improves the detection on infected devices not used for training. In future work, we will study better admission rules on datasets from other laboratories.

\vspace{-5pt}\vspace{-5pt}
\bibliographystyle{splncs04}
\bibliography{references}

\end{document}